\documentclass{JFM-FLM_Au}
\usepackage{subcaption}
\usepackage{amsmath}    
\usepackage{amssymb}    
\usepackage[markup=underlined,authormarkup=superscript]{changes}

\usepackage{xcolor}

\makeatletter
\newcommand{\sublabel}[2]{{\protected@edef\@currentlabel{\theequation\textit{#1}}\label{#2}}}
\makeatother

\lefttitle{L. Guanhan \& R. R. Kerswell}
\righttitle{Journal of Fluid Mechanics}

\title{The effect of shear-thinning on the linear instabilities of viscoelastic channel and pipe flow}

\author{Li Guanhan\aff{1}, Rich R. Kerswell\aff{1}}

\affiliation{\aff{1}Department of Applied Mathematics and Theoretical Physics, University of Cambridge, Wilberforce Road, Cambridge CB3 0WA, UK}

\corresau{Li Guanhan, \email{gl523@cam.ac.uk}}

\begin{document}
\maketitle

\begin{abstract}
Motivated by their likely role in elastic and elasto-inertial turbulence, we examine how shear thinning changes the centre-mode instability of pipe and channel flow and the Tollmien--Schlichting (TS) instability of channel flow at large Weissenberg number $W$.
The stability properties of three commonly-used shear-thinning models - FENE-P, simplified Phan-Thien--Tanner (sPTT) and Giesekus - are compared with those of the non-shear-thinning Oldroyd-B fluid. Reassuringly this reveals a certain level of robustness across the four models and two geometries: despite quantitative differences, they mostly possess the same stability features. In particular, 1. all give inertialess centre mode instabilities in a pipe and a channel - a new finding for Oldroyd-B, FENE-P and Giesekus in a pipe, 2. all have the same centre mode upper branch behaviour where  the Reynolds number $Re \sim W^3$, and 3. all have a TS neutral curve which survives to arbitrarily large $W$ in a channel, although the $Re$-asymptote is independent of $W$ for all but the Oldroyd-B model where $Re \sim W$. The centre mode lower branch in a channel is the most sensitive to shear-thinning and for commonly-used values of shear-thinning turns away at low $W$ from the $Re \sim W$ Oldroyd-B branch to steeply plunge  down to $Re=0$ with $W$ increasing little (as seen for Oldroyd-B in the pipe). A simple criterion for where the shear-thinning neutral curves deviate from the Oldroyd-B ones is outlined. Finally, the results highlight the importance in the channel of 3D disturbances for the shear-thinning models (particularly FENE-P) which have no analogue of Squire's theorem.

\end{abstract}


\newpage
\section{Introduction}
\label{sec:intro}

Dilute polymer solutions become chaotic at Reynolds numbers far below those of Newtonian turbulence, either through elastic turbulence, which persists without inertia \citep{groisman2000}, or through elasto-inertial turbulence, in which elasticity and inertia act together \citep{samanta2013}. How these states arise in straight channels and pipes remains an outstanding question \citep{datta2022,dubief2023}. Two linear instabilities are candidates. The first is the centre-mode instability, which is concentrated near the centreline and was found in pipe flow \citep{garg2018,chaudhary2021} and in channel flow \citep{khalid2021}. In the channel it extends down to zero Reynolds number for very dilute solutions \citep{khalid2021prl}. The second is the Tollmien--Schlichting (TS) instability of channel flow. Its critical-layer structure resembles that of elasto-inertial turbulence \citep{shekar2019}, into which TS-like nonlinear states have been followed \citep{shekar2021}. Beyond these two, there is a further third possibility, the polymer diffusive instability \citep{beneitez2023}. This requires polymer diffusivity which is not included here so that the focus can be on  the centre mode and Tollmien-Schlichting instabilities.

Both instabilities are now well understood for an Oldroyd-B fluid at large Weissenberg number $W$. The neutral curve of the centre mode has an upper branch where the Reynolds number $Re \sim W^3$, and a lower branch where $Re \sim W$. In pipe flow, \citet{garg2018} and \citet{chaudhary2021} found both the upper-branch and lower-branch scalings numerically while \citet{dongzhang2022} and \citet{wan2022} solved the reduced asymptotic problems.  In channel flow, \citet{kerswellpage2024} treated both branches with and without inertia. Most recently, \citet{guanhan2027} have shown that the critical Reynolds number for the Tollmien-Schlichting instability grows as $Re\approx292(1-\beta)W$, where $\beta$ is the solvent-to-total viscosity ratio.

The Oldroyd-B model, however, lets the polymer stretch without limit and does not shear-thin, unlike real polymer solutions \citep[e.g.][]{castillo2022}. Finite extensibility is known to modify both instabilities in channel flow of finitely extensible nonlinear elastic (FENE-type) fluids \citep{zhang2013,buza2022,khalid2025}. For channel flow of a Giesekus fluid, \citet{grillet2002} found an inertialess instability driven near the wall, \citet{furlan2022} showed that Squire's theorem fails, and \citet{richardsonjones2025} reported a centre-mode instability that reaches $Re=0$. Recently, \citet{skene2026} found a purely elastic centre mode in channel and pipe flow of a simplified Phan-Thien--Tanner (sPTT) fluid. Interestingly, in the channel the most unstable centre mode disturbance is three-dimensional (3D) except near $\beta=1$.

Three questions remain. The first is whether the centre mode of pipe flow can be purely elastic in other fluids. It has been reported to need inertia in an Oldroyd-B fluid \citep{chaudhary2021,skene2026}, and no purely elastic instability has been reported in a FENE-P fluid \citep{skene2026}. The second is what happens to both instabilities at large $W$ once the polymer stress is bounded. The third is how much is missed by two-dimensional (2D) calculations when Squire's theorem no longer holds. In this paper we address these questions by comparing the FENE-P, sPTT and Giesekus models with the Oldroyd-B model over many decades of $W$. After formulating the problem in \S\,\ref{sec:formulation}, we consider pipe flow in \S\,\ref{sec:pipe} and channel flow in \S\,\ref{sec:channel}. Conclusions are drawn in \S\,\ref{sec:conclusions}.

\section{Formulation}
\label{sec:formulation}

\subsection{Governing equations}
\label{sec:equations}

We consider pressure-driven flow of an incompressible dilute polymer solution in a plane channel and in a circular pipe at a fixed mean pressure gradient. Lengths are scaled with the channel half-width or pipe radius $h$, so that $-1\leqslant y\leqslant 1$ in the channel and $0\leqslant r\leqslant 1$ in the pipe, and velocities with the centreline velocity $U_c$ of the laminar Newtonian flow driven by the same pressure gradient. In both geometries $x$ is the streamwise coordinate, i.e.\ the axial one in the pipe. The governing equations are
\refstepcounter{equation}\label{eq:momentum}\sublabel{a}{eq:momentum:a}\sublabel{b}{eq:momentum:b}%
\begin{equation}
\nabla\cdot\boldsymbol{u}=0,\qquad
Re\left(\frac{\partial\boldsymbol{u}}{\partial t}+\boldsymbol{u}\cdot\nabla\boldsymbol{u}\right)=-\nabla\mathcal P+\beta\nabla^2\boldsymbol{u}+\nabla\cdot\boldsymbol{\mathcal T},
\tag{\theequation\textit{a}--\textit{b}}
\end{equation}
\begin{equation}
\frac{\partial\boldsymbol{\mathcal C}}{\partial t}+\boldsymbol{u}\cdot\nabla\boldsymbol{\mathcal C}-(\nabla\boldsymbol{u})^{\mathrm T}\cdot\boldsymbol{\mathcal C}-\boldsymbol{\mathcal C}\cdot\nabla\boldsymbol{u}
=-\frac{1}{W}\,\boldsymbol{\mathcal{R}}(\boldsymbol{\mathcal C}),
\label{eq:conformation}
\end{equation}
where $\boldsymbol u$ is the velocity, $\mathcal P$ the pressure, $\boldsymbol{\mathcal C}$ the conformation tensor, $\boldsymbol{\mathcal T}$ the polymer stress and $\boldsymbol{\mathcal R}$ the relaxation term. The Reynolds number, the Weissenberg number and the solvent-to-total viscosity ratio are
\refstepcounter{equation}\label{eq:groups}\sublabel{a}{eq:groups:a}\sublabel{b}{eq:groups:b}\sublabel{c}{eq:groups:c}%
\begin{equation}
Re:=\frac{U_c h}{\nu},\qquad W:=\frac{\lambda U_c}{h},\qquad \beta:=\frac{\nu_s}{\nu},
\tag{\theequation\textit{a}--\textit{c}}
\end{equation}
where $\lambda$ is the polymer relaxation time and $\nu=\nu_s+\nu_p$ is the total kinematic viscosity at zero shear rate, $\nu_s$ and $\nu_p$ being the solvent and polymer kinematic viscosities respectively.

We compare the Oldroyd-B \citep{oldroyd1950}, FENE-P \citep{bird1980}, sPTT \citep{phanthien1977} and Giesekus \citep{giesekus1982} models, given respectively by
\begin{alignat}{4}
&\text{Oldroyd-B}\;\;&&\boldsymbol{\mathcal R}=\boldsymbol{\mathcal C}-\boldsymbol I,
&&\;\;\boldsymbol{\mathcal T}=\frac{1-\beta}{W}\left(\boldsymbol{\mathcal C}-\boldsymbol I\right),
&&
\label{eq:OB}\\
&\text{FENE-P}&&\boldsymbol{\mathcal R}=f\boldsymbol{\mathcal C}-\boldsymbol I,
&&\;\;\boldsymbol{\mathcal T}=\frac{1-\beta}{W}\left(f\boldsymbol{\mathcal C}-\boldsymbol I\right),
&&\;\;\; f=\frac{b-3}{b-\mathrm{tr}\,\boldsymbol{\mathcal C}},
\label{eq:FENEP}\\
&\text{sPTT}&&\boldsymbol{\mathcal R}=f\left(\boldsymbol{\mathcal C}-\boldsymbol I\right),
&&\;\;\boldsymbol{\mathcal T}=\frac{1-\beta}{W}\left(\boldsymbol{\mathcal C}-\boldsymbol I\right),
&&\;\;\; f=1+\frac{\mathrm{tr}\,\boldsymbol{\mathcal C}-3}{b},
\label{eq:sPTT}\\
&\text{Giesekus}&&\boldsymbol{\mathcal R}=\boldsymbol{\mathcal C}-\boldsymbol I+\frac{2}{3b}\left(\boldsymbol{\mathcal C}-\boldsymbol I\right)^2,
&&\;\;\boldsymbol{\mathcal T}=\frac{1-\beta}{W}\left(\boldsymbol{\mathcal C}-\boldsymbol I\right).
&&
\label{eq:Giesekus}
\end{alignat}
The common parameter $b$ is related to the usual model parameters by
\refstepcounter{equation}\label{eq:bdef}\sublabel{a}{eq:bdef:a}\sublabel{b}{eq:bdef:b}\sublabel{c}{eq:bdef:c}%
\begin{equation}
b=L^2\quad\text{(FENE-P)},\qquad b=\frac{1}{\epsilon}\quad\text{(sPTT)},\qquad b=\frac{2}{3\alpha}\quad\text{(Giesekus)},
\tag{\theequation\textit{a}--\textit{c}}
\end{equation}
where $L$ is the maximum extensibility, $\epsilon$ the extensibility parameter and $\alpha$ the mobility parameter. 
FENE-P bounds the chain extension by $\mathrm{tr}\,\boldsymbol{\mathcal C}<b$, whereas sPTT and Giesekus bound the polymer stress through a stretch-dependent relaxation rate. All three shear-thin and reduce to Oldroyd-B as $b\to\infty$. The factor $2/3$ in \eqref{eq:bdef:c} makes them shear-thin at the same rate in weak shear, so that they are compared at the same degree of nonlinearity. In all figures below, Oldroyd-B data is plotted using black lines, FENE-P green, sPTT red and Giesekus blue.

\subsection{Laminar base flow}
\label{sec:base}

The base state is the steady, unidirectional laminar flow denoted by italic capital letters - velocity $\boldsymbol U=(U,0,0)$, pressure $P$, conformation tensor $\boldsymbol C$ and polymer stress $\boldsymbol T$ - as opposed to the calligraphic symbols reserved for full fields. We also write $U_0$ for the value of $U$ on the centreline, $D$ for $d/dy$ or $d/dr$, and the indices 1, 2 and 3 for the streamwise, cross-stream and spanwise (or azimuthal) directions. The Oldroyd-B base velocity is the Newtonian one, $U=1-y^2$ in the channel and $U=1-r^2$ in the pipe. For sPTT, the steady form of \eqref{eq:conformation} gives the base conformation
\refstepcounter{equation}\label{eq:basesPTT}\sublabel{a}{eq:basesPTT:a}\sublabel{b}{eq:basesPTT:b}\sublabel{c}{eq:basesPTT:c}%
\begin{equation}
C_{22}=C_{33}=1,\qquad C_{12}=\frac{W\,DU}{f},\qquad C_{11}=1+\frac{2W^2(DU)^2}{f^2}.
\tag{\theequation\textit{a}--\textit{c}}
\end{equation}
For FENE-P, multiplying the steady form of \eqref{eq:conformation} by $f$ shows that $f\boldsymbol C$ satisfies the sPTT equation, so that $\boldsymbol C$ is \eqref{eq:basesPTT} divided by $f$. Inserting $\mathrm{tr}\,\boldsymbol C$ into the definition of $f$ then gives the same cubic in both models,
\begin{equation}
f^3-f^2=\frac{2W^2(DU)^2}{b},
\label{eq:cubic}
\end{equation}
and the same shear stress $T_{12}=(1-\beta)DU/f$, while the streamwise momentum equation gives
\refstepcounter{equation}\label{eq:shearbalance}\sublabel{a}{eq:shearbalance:a}\sublabel{b}{eq:shearbalance:b}%
\begin{equation}
\beta DU+T_{12}=-2y\quad\text{(channel)},\qquad \beta DU+T_{12}=-2r\quad\text{(pipe)}.
\tag{\theequation\textit{a}--\textit{b}}
\end{equation}
FENE-P and sPTT therefore have the same laminar velocity and the same laminar stress, and they differ only in their response to disturbances. Their velocity and shear stress depend on $W$ and $b$ only through the ratio $W/\sqrt b$, as do those of the Giesekus flow  up to corrections of $O(1/b)$.

For $W\gg\sqrt b$ and $\beta>0$ the polymer shear stress is `shear-thinned' away, and all three laminar flows tend to that of the solvent   alone. The centreline velocity is then $U_0=1/\beta$, and the Reynolds number based on $U_0$ and the solvent viscosity is $Re/\beta^2$. The TS wave of this solvent flow is critical at
\begin{equation}
Re=5772.22\,\beta^2,
\label{eq:ReN}
\end{equation}
where $5772.22$ is the critical Reynolds number of Newtonian channel flow \citep{orszag1971}.

The key quantity in what follows is $\mathrm{tr}\,\boldsymbol C/b$, through which the nonlinearity enters all three models. In the Oldroyd-B laminar flow $\mathrm{tr}\,\boldsymbol C=3+2W^2(DU)^2$, so that, up to a numerical factor,
\refstepcounter{equation}\label{eq:estimate}\sublabel{a}{eq:estimate:a}\sublabel{b}{eq:estimate:b}%
\begin{equation}
\frac{\mathrm{tr}\,\boldsymbol C}{b}\sim\frac{W^2y^2}{b}\quad\text{(channel)},\qquad \frac{\mathrm{tr}\,\boldsymbol C}{b}\sim\frac{W^2r^2}{b}\quad\text{(pipe)}.
\tag{\theequation\textit{a}--\textit{b}}
\end{equation}
A disturbance confined to a distance of $O(1/W)$ from the centreline therefore sees a nonlinearity of only $O(1/b)$ at every $W$, whereas one that fills the flow feels shear thinning once $W=O(\sqrt b)$. This estimate is used throughout the paper.

\subsection{Linear stability problem}
\label{sec:linear}

We perturb the base state with 3D normal modes, so that
\refstepcounter{equation}\label{eq:normalmode}\sublabel{a}{eq:normalmode:a}\sublabel{b}{eq:normalmode:b}%
\begin{align}
\left(\boldsymbol u,\mathcal P,\boldsymbol{\mathcal C}\right)&=\left(\boldsymbol U,P,\boldsymbol C\right)+\left(\hat{\boldsymbol u},\hat p,\hat{\boldsymbol c}\right)(y)\,
\mathrm{e}^{\mathrm{i}\left(k_x x+k_z z-k_x c\,t\right)}\quad\text{(channel)},\tag{\theequation\textit{a}}\\
\left(\boldsymbol u,\mathcal P,\boldsymbol{\mathcal C}\right)&=\left(\boldsymbol U,P,\boldsymbol C\right)+\left(\hat{\boldsymbol u},\hat p,\hat{\boldsymbol c}\right)(r)\,
\mathrm{e}^{\mathrm{i}\left(k_x x+n\theta-k_x c\,t\right)}\quad\text{(pipe)},\tag{\theequation\textit{b}}
\end{align}
where the real part is understood, $\hat{\boldsymbol u}=(\hat u,\hat v,\hat w)$ in the channel and $(\hat u_x,\hat u_r,\hat u_\theta)$ in the pipe, $\theta$ is the azimuthal angle, $k_x$ and $k_z$ are the streamwise and spanwise wavenumbers, $n$ is the integer azimuthal wavenumber and $c=c_r+\mathrm{i}c_i$ is the complex phase speed. A mode is unstable if $c_i>0$ and neutral if $c_i=0$.
In the pipe, the only non-axisymmetric ($n\neq0$) neutral modes found were at very high $Re$ and in the Giesekus model. As a result the main text concentrates on the axisymmetric modes ($n=0$) found across all four models leaving a brief discussion of these Giesekus-specific non-axisymmetric modes (which are not centre modes) to appendix~\ref{app:n1}.

By Squire's theorem for Oldroyd-B fluids \citep{bistagnino2007}, we need only consider 2D disturbances ($k_z=0$) in that case. For the nonlinear models the theorem fails, as \citet{furlan2022} showed for Giesekus, because Squire's transformation changes $W$, on which their base velocity depends. Three-dimensional disturbances must then be computed.

We interpret the eigenfunctions with the Orr--Sommerfeld (OS) form of the linearised equations. The conformation perturbation obeys
\begin{equation}
\mathrm{i}k_x(U-c)\,\hat{\boldsymbol c}+\hat v\,D\boldsymbol C-(\nabla\hat{\boldsymbol u})^{\mathrm T}\cdot\boldsymbol C-\boldsymbol C\cdot\nabla\hat{\boldsymbol u}-(\nabla\boldsymbol U)^{\mathrm T}\cdot\hat{\boldsymbol c}-\hat{\boldsymbol c}\cdot\nabla\boldsymbol U=-\frac{1}{W}\,\hat{\boldsymbol{\mathcal R}},
\label{eq:linconf}
\end{equation}
where $\nabla=(\mathrm{i}k_x,D,\mathrm{i}k_z)$ and $\hat{\boldsymbol{\mathcal R}}$ is the linearised relaxation term. For FENE-P and sPTT the latter is respectively
\refstepcounter{equation}\label{eq:Rhat}\sublabel{a}{eq:Rhat:a}\sublabel{b}{eq:Rhat:b}%
\begin{equation}
\hat{\boldsymbol{\mathcal R}}=f\hat{\boldsymbol c}+\frac{f^2\,\mathrm{tr}\,\hat{\boldsymbol c}}{b-3}\,\boldsymbol C
\qquad\text{and}\qquad
\hat{\boldsymbol{\mathcal R}}=f\hat{\boldsymbol c}+\frac{\mathrm{tr}\,\hat{\boldsymbol c}}{b}\left(\boldsymbol C-\boldsymbol I\right),
\tag{\theequation\textit{a}--\textit{b}}
\end{equation}
where $f$ now takes its laminar value and the last terms come from its perturbation. Since \eqref{eq:linconf} gives $\hat{\boldsymbol c}$ algebraically in terms of the velocity and its derivatives, eliminating the pressure leaves a fourth-order equation for the wall-normal velocity $\hat v$, coupled if $k_z\neq0$ to a second-order equation for the wall-normal vorticity $\hat\omega_y=\mathrm{i}k_z\hat u-\mathrm{i}k_x\hat w$. In the pipe it leaves a fourth-order equation for the radial velocity $\hat u_r$.

The TS instability has a $\hat v$ that is even in $y$ and a phase speed well below $U_0$. It is unstable above a critical $Re$, found by minimising over the wavenumbers. The centre mode has a $\hat v$ that is odd in $y$ and a phase speed close to $U_0$. It is unstable between a lower and an upper branch, which meet at the lowest onset, i.e.\ at the smallest unstable $W$. If the lower branch reaches $Re=0$, the instability is purely elastic, and we write $W_0$ for the value of $W$ there.

%
%

\section{Pipe flow}
\label{sec:pipe}

\begin{figure}
  \centering
  \includegraphics[width=\textwidth]{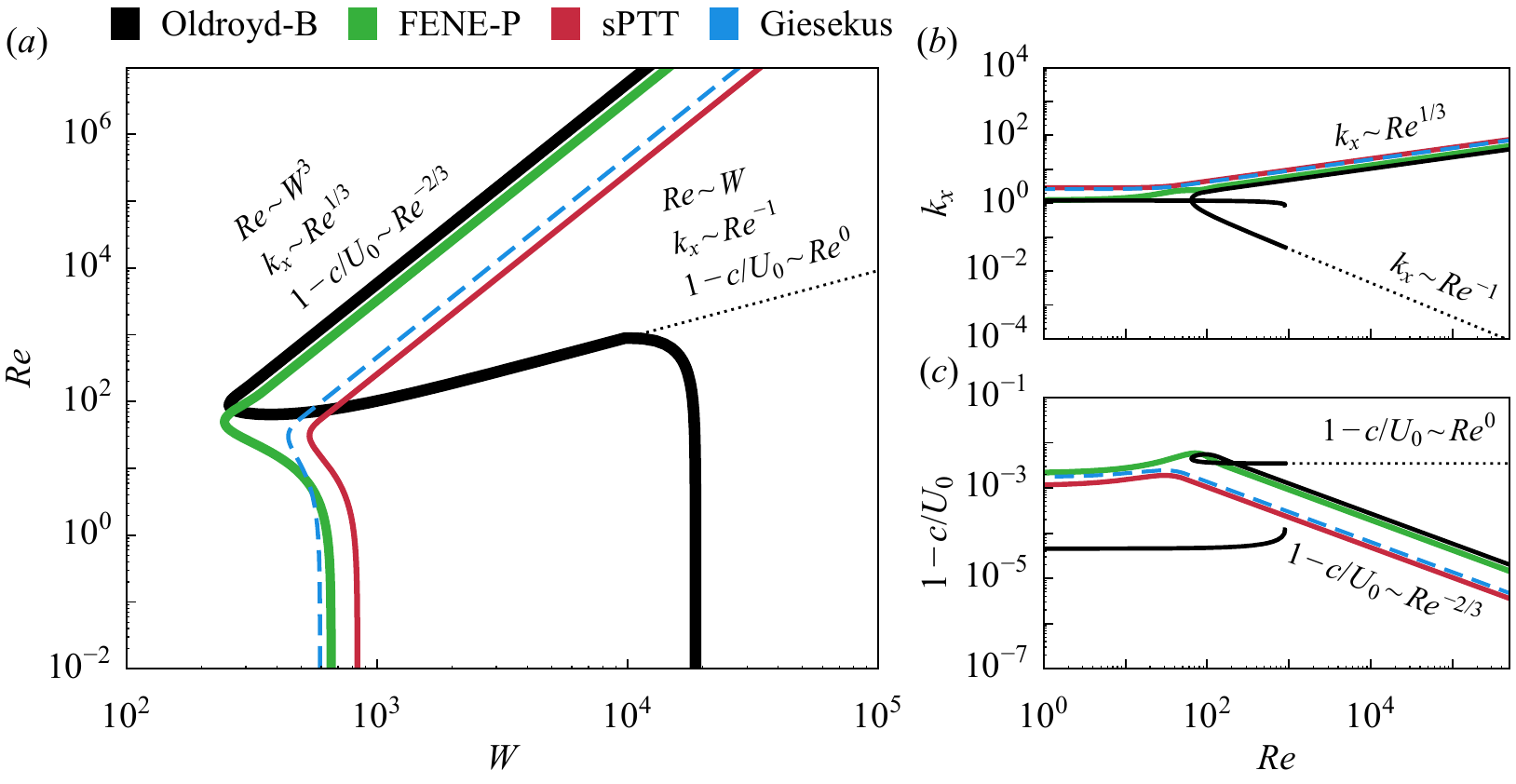}
  \caption{Pipe flow, centre mode, $\beta=0.98$, $b=6.25\times10^4$. (\textit{a}) Neutral curves, and along them (\textit{b}) $k_x$ and (\textit{c}) $1-c/U_0$ against $Re$. The thin dotted lines continue the Oldroyd-B lower branch inside the unstable region, beyond the switch to the second branch. This figure shows that the centre mode is unstable at $Re=0$ in all four fluids, which is reported here for the first time for Oldroyd-B, FENE-P and Giesekus pipe flow.}
  \label{fig:pipe_headline}
\end{figure}

Figure~\ref{fig:pipe_headline} compares the neutral curves of the centre mode in the four fluids at $\beta=0.98$ and $b=6.25\times10^4$. All four reach $Re=0$. To our knowledge, this is the first purely elastic centre mode reported in pipe flow of an Oldroyd-B, a FENE-P or a Giesekus fluid. This Oldroyd-B result is at variance with \citet{skene2026}, who report no centre mode at $Re=0$, and \citet{chaudhary2021}, who found the instability only for $Re\gtrsim63$.

The Oldroyd-B neutral curve has an upper branch where
\refstepcounter{equation}\label{eq:branches}\sublabel{a}{eq:branches:a}\sublabel{b}{eq:branches:b}\sublabel{c}{eq:branches:c}\sublabel{d}{eq:branches:d}\sublabel{e}{eq:branches:e}\sublabel{f}{eq:branches:f}%
\begin{equation}
Re\sim W^3,\qquad k_x\sim Re^{1/3},\qquad 1-\frac{c}{U_0}\sim Re^{-2/3},
\tag{\theequation\textit{a}--\textit{c}}
\end{equation}
\citep{garg2018,chaudhary2021,dongzhang2022} and a lower branch where
\begin{equation}
Re\sim W,\qquad k_x\sim Re^{-1},\qquad 1-\frac{c}{U_0}\sim Re^{0}
\tag{\theequation\textit{d}--\textit{f}}
\end{equation}
\citep{wan2022}.
But here we find that for $\beta>0.910$ the neutral curve does not follow the $k_x=O(1/Re)$ lower branch but switches to a second branch with $k_x=O(1)$, which reaches $Re=0$. In figure~\ref{fig:pipe_headline}, where $\beta=0.98$, the switch occurs at $W\approx9.8\times10^3$ and $Re\approx890$. The second branch has $k_x \approx 1.2$ and falls to $Re=0$ at $W_0=1.87\times10^4$, while the $k_x \sim 1/Re$ lower branch continues inside this $k_x=O(1)$ unstable region.

The three nonlinear models keep the upper-branch scalings. At the $b$ shown, their upper branches lie inside that of Oldroyd-B, displaced to larger $W$ and hence to smaller $Re/W^3$. Their lower branches fall directly to $Re=0$, at $W_0=657$ for FENE-P, $593$ for Giesekus and $836$ for sPTT (this confirms what was recently found for sPTT by \citet{skene2026}). 

\begin{figure}
  \centering
  \includegraphics[width=\textwidth]{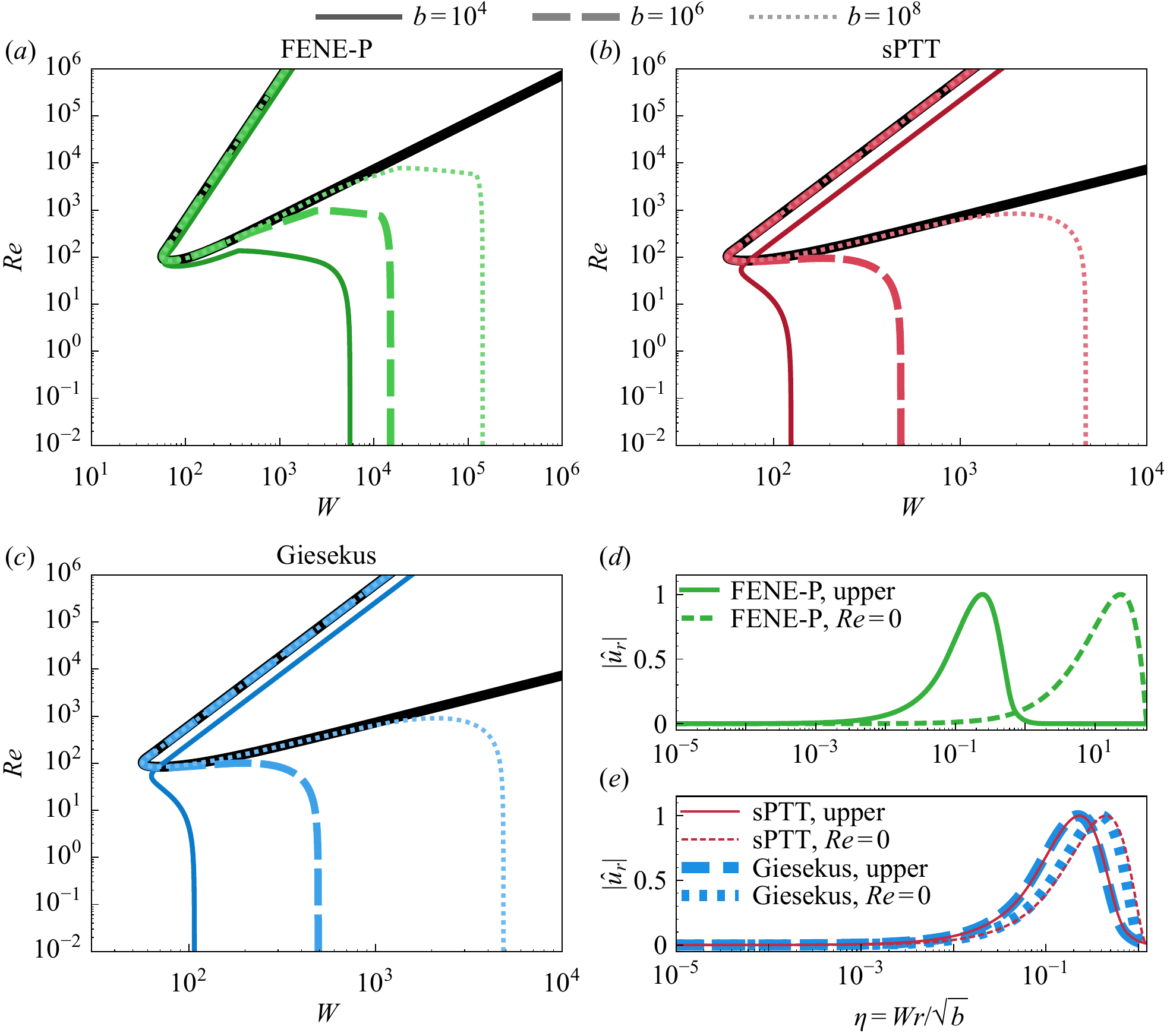}
\caption{Pipe flow, centre mode, $\beta=0.9$. (\textit{a}--\textit{c}) Neutral curves for $b=\{10^4, 10^6, 10^8\}$, with Oldroyd-B in black. (\textit{d},\,\textit{e}) Radial velocity $|\hat u_r|$, normalised by its maximum, against the rescaled coordinate $\eta=Wr/\sqrt b$ at $b=10^4$, on the upper branch as $W\to\infty$ and at $Re=0$, $W=W_0$. At $Re=0$ the mode extends over the whole pipe, with the wall at $\eta=W_0/\sqrt b$, and $\eta$ is used only for simplicity. This figure indicates that only the lower branch depends strongly on $b$, because its mode fills the pipe while that of the upper branch stays near the axis.}
  \label{fig:pipe}
\end{figure}

Figure~\ref{fig:pipe}(\textit{a}--\textit{c}) varies $b$ at $\beta=0.9$. The nonlinear models converge to Oldroyd-B as $b\to\infty$ as they should, but the convergence takes a different form on the two branches. For $b\geqslant10^6$ the upper branch almost lies on that of Oldroyd-B at every $W$, whereas the lower branch leaves it at $W=O(\sqrt b)$ and then falls to $Re=0$. It does so at $W_0\approx0.5\sqrt b$ in the sPTT and Giesekus fluids, but only at about $15\sqrt b$ in the FENE-P fluid.
The estimate \eqref{eq:estimate:b} explains this difference, because the two eigenfunctions occupy different parts of the flow \citep{dongzhang2022}. On the upper branch the eigenfunction is confined to $r\sim1/W$, so that $\mathrm{tr}\,\boldsymbol C/b=O(1/b)$ at every $W$ and the branch stays close to Oldroyd-B when $b$ is large. On the lower branch it fills $r=O(1)$, so that $\mathrm{tr}\,\boldsymbol C/b\sim W^2/b$ and the branch departs once $W/\sqrt b=O(1)$.

The eigenfunctions in figure~\ref{fig:pipe}(\textit{d},\,\textit{e}) show the contrast directly, in terms of the rescaled coordinate $\eta=Wr/\sqrt b$. On the upper branch the radial velocity depends on $\eta$ alone as $W\to\infty$. It peaks at $\eta=0.24$, $0.23$ and $0.22$ for FENE-P, sPTT and Giesekus, and has decayed near $\eta\approx1$. At $Re=0$, where the instability is purely elastic, the mode extends over the whole pipe and peaks at $r=0.42$, $0.36$ and $0.36$, well inside the bulk of the flow. For $Re=0$ the coordinate $\eta$ is used only for simplicity, and the wall lies at $\eta=W_0/\sqrt b$, which is $56$ for FENE-P, $1.2$ for sPTT and $1.1$ for Giesekus.

\begin{figure}
  \centering
  \includegraphics[width=\textwidth]{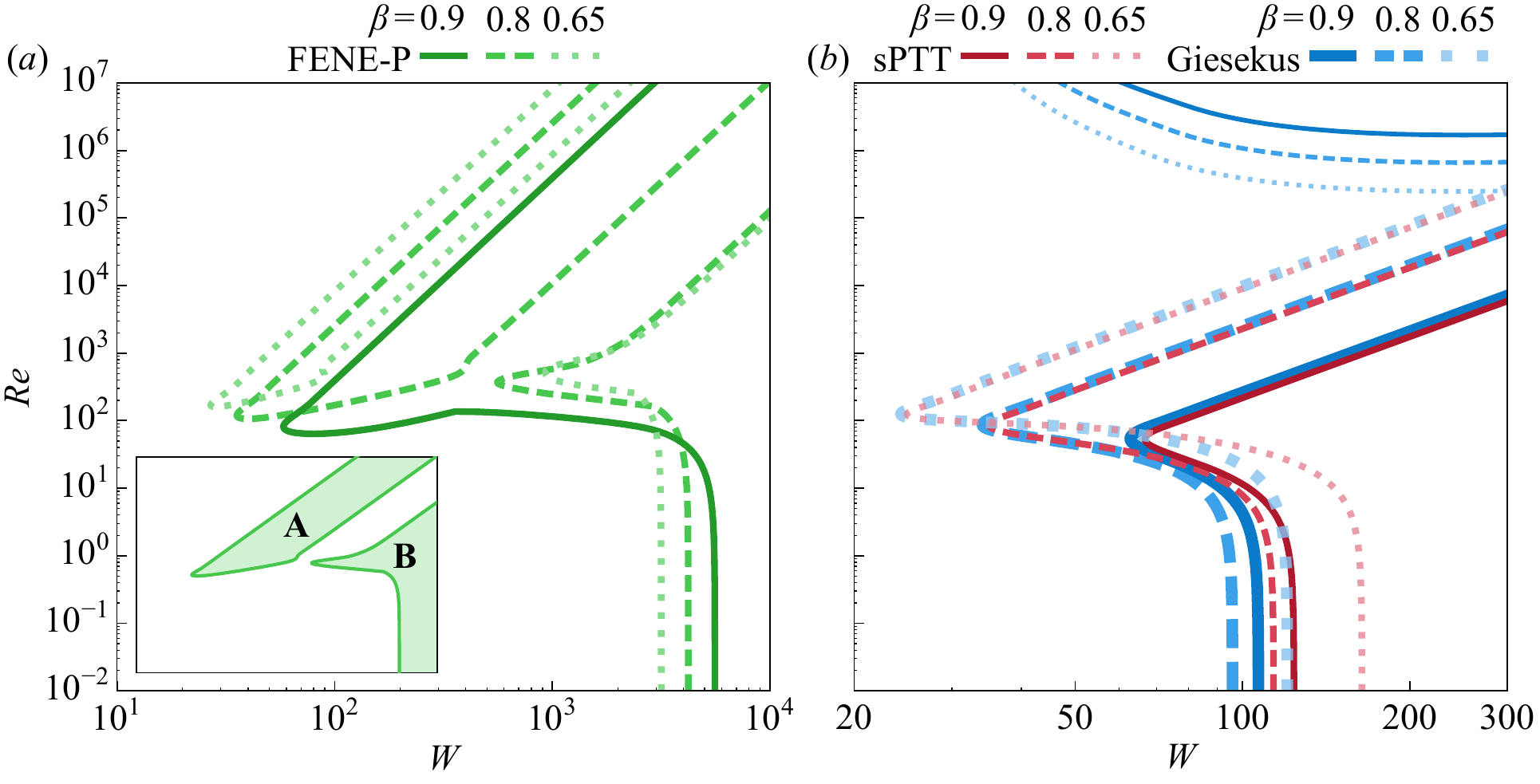}
  \caption{Pipe flow, centre mode, $b=10^4$. Neutral curves at $\beta=\{0.65,0.8,0.9\}$ for (\textit{a}) FENE-P, where the inset shades the unstable regions A and B at $\beta=0.8$, and (\textit{b}) sPTT and Giesekus, where the thin lines at the largest $Re$ are for the non-axisymmetric $n=1$ mode of the Giesekus fluid (see appendix~\ref{app:n1}). As shown, only FENE-P has two unstable centre-mode regions, and only region B reaches $Re=0$.}
  \label{fig:pipe_beta}
\end{figure}

Lowering $\beta$ shows where the purely elastic instability of the FENE-P fluid comes from. At $\beta=0.8$ and $0.65$ this fluid has two unstable regions (figure~\ref{fig:pipe_beta}\textit{a}), which are shaded in the inset for $\beta=0.8$. Region A is the usual centre-mode region, with its lowest onset at $(W,Re)=(36,119)$ for $\beta=0.8$ and $(27,170)$ for $\beta=0.65$. Its lower branch turns upwards and never reaches $Re=0$. Region B starts at a much larger $W$, with its lowest onset at $(558,368)$ for $\beta=0.8$ and $(928,518)$ for $\beta=0.65$. It is the one that reaches $Re=0$, at $W_0=4.21\times10^3$ for $\beta=0.8$ and $3.16\times10^3$ for $\beta=0.65$. At $\beta=0.9$ the two have merged into a single region with $W_0=5.57\times10^3$. Region B is therefore the origin of the purely elastic instability of FENE-P pipe flow.

In contrast, the sPTT and Giesekus fluids have a single unstable centre-mode region at each $\beta$, which reaches $Re=0$ at $W_0$ between roughly $100$ and $200$, with Giesekus slightly the more unstable (figure~\ref{fig:pipe_beta}\textit{b}). Since FENE-P and sPTT have the same laminar flow, the second region is likely to come from the way in which the FENE-P chains respond to a disturbance.

\begin{figure}
  \centering
  \includegraphics[width=0.9\textwidth]{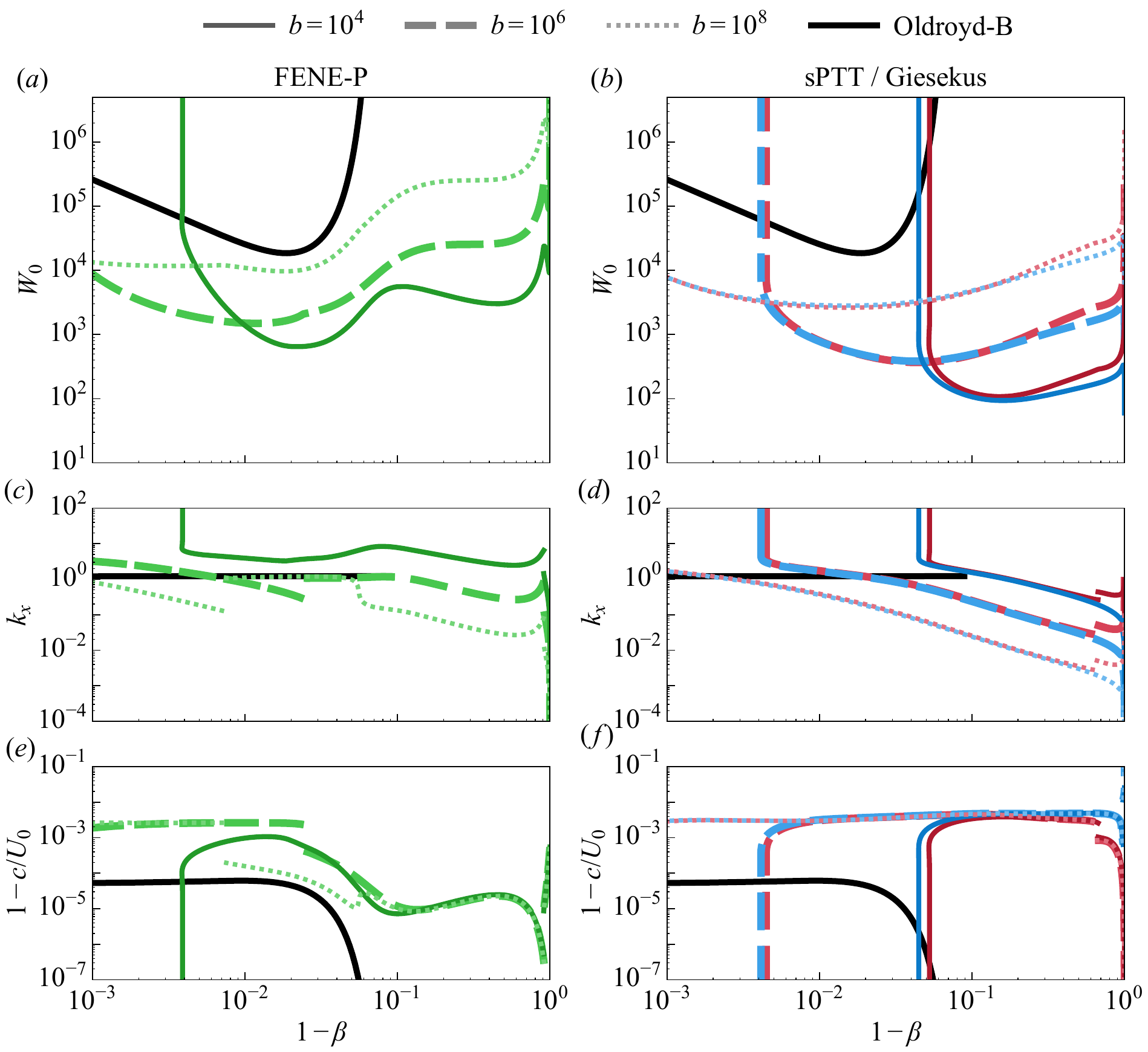}
  \caption{Pipe flow, centre mode at $Re=0$ for $0<\beta\leqslant0.999$, with FENE-P (green) on the left, sPTT (red) and Giesekus (blue) on the right, and Oldroyd-B in black. (\textit{a},\,\textit{b}) $W_0$ against $1-\beta$ and, along the same curves, (\textit{c},\,\textit{d}) $k_x$ and (\textit{e},\,\textit{f}) $1-c/U_0$. The curves in (\textit{c}--\textit{f}) break where the lowest $W_0$ passes from one local minimum over $k_x$ to another. The key observation is that increasing $b$ extends the purely elastic mode to all $\beta$ in this range, first in the FENE-P fluid and then in the other two.}
  \label{fig:onset_pipe}
\end{figure}

\begin{table}
  \centering
  \begin{tabular}{llcccc}
    \toprule
     & & $b=10^2$ & $b=10^4$ & $b=10^6$ & $b=10^8$\\
    \midrule
    Pipe & FENE-P & & $647$ $(0.978)$ & $1.49\times10^3$ $(0.988)$ & $9.68\times10^3$ $(0.982)$\\
     & sPTT & & $108$ $(0.848)$ & $367$ $(0.956)$ & $2.63\times10^3$ $(0.985)$\\
     & Giesekus & & $93.5$ $(0.840)$ & $383$ $(0.957)$ & $2.82\times10^3$ $(0.985)$\\[4pt]
    Channel & FENE-P, 2D & none & $177$ $(0.980)$ & $500$ $(0.991)$ & \\
     & FENE-P, 3D & $19.8$ $(0.012)$ & $100$ $(0.001)$ & $359$ $(0.981)$ & \\
     & sPTT, 2D & $81.4$ $(0.564)$ & $74.3$ $(0.927)$ & $249$ $(0.981)$ & \\
     & Giesekus, 2D & $36.9$ $(0.515)$ & $73.2$ $(0.927)$ & $260$ $(0.982)$ & \\
    \bottomrule
  \end{tabular}
  \caption{Lowest $W_0$ at $Re=0$ over $0.001\leqslant\beta\leqslant0.999$, with the $\beta$ at which it occurs in brackets. Blank entries were not considered. The Oldroyd-B values are $1.86\times10^4$ $(0.981)$ in the pipe and $969$ $(0.9937)$ in the channel. This table shows that shear thinning lowers the $W$ needed for a purely elastic centre mode, and that the channel needs a smaller $W$ than the pipe at the same $b$.}
  \label{tab:W0}
\end{table}

Figure~\ref{fig:onset_pipe}(\textit{a},\,\textit{b}) follows $W_0$ over $\beta\in(0,0.999]$, with the Oldroyd-B fluid as the limit $b\to\infty$. In the pipe the lowest $W_0$ increases with $b$ in every model (table~\ref{tab:W0}) but stays below that of Oldroyd-B, so that shear thinning lowers the Weissenberg number needed for a purely elastic centre mode. Giesekus has a lower minimum than sPTT at $b=10^4$, but not at $b=10^6$ and $10^8$.

The range of $\beta$ with a purely elastic mode widens as $b$ increases although $W_0$ must diverge as $b \rightarrow \infty$ for values of $\beta$ with no corresponding Oldroyd-B elastic mode. At $b=10^4$ its dilute end lies at $1-\beta=0.0038$ for FENE-P, $0.052$ for sPTT and $0.045$ for Giesekus. At $b=10^6$ FENE-P is already unstable at every $\beta$ in this range, whereas sPTT and Giesekus are so only at $b=10^8$. The lowest $W_0$ of FENE-P is larger than that of the other two at every $b$ (table~\ref{tab:W0}), but FENE-P needs a much smaller $b$ to be unstable over the whole range.

The Oldroyd-B fluid is unstable at $Re=0$ for $\beta>0.910$, through the branch switching on the lower branch in figure~\ref{fig:pipe_headline}. In figure~\ref{fig:onset_pipe}(\textit{c}--\textit{f}) this separate mode has $k_x\approx1.2$ and a phase speed close to $U_0$. Its $W_0$ lies far above the $W$ examined by \citet{chaudhary2021}, whose lowest critical $Re$ occurs at $W\approx600$.

The wavenumber and phase speed at onset show that, except in dilute solutions, FENE-P becomes unstable through a different branch from the other two (figure~\ref{fig:onset_pipe}\textit{c}--\textit{f}). In the sPTT and Giesekus fluids, for $1-\beta$ up to about $0.6$, $k_x$ decreases as $1-\beta$ increases, while $1-c/U_0$ hardly depends on $b$ and stays between about $2\times10^{-3}$ and $5\times10^{-3}$ except near the dilute end. In the FENE-P fluid $1-c/U_0$ is similar at small $1-\beta$, but it has fallen to about $10^{-5}$ by $1-\beta\approx0.1$, so that the critical point, where $U=c$, lies much closer to the axis. This onset comes from region B in figure~\ref{fig:pipe_beta}(\textit{a}). For $b=10^6$ and $10^8$ part of the fall is abrupt. At $1-\beta\approx0.024$ and $0.0073$ respectively, the lowest $W_0$ passes to another local minimum over $k_x$, where $k_x\approx1.1$ is close to that of the Oldroyd-B mode. A further switch at $1-\beta\approx0.91$ produces the sharp peak of $W_0$ in figure~\ref{fig:onset_pipe}(\textit{a}).

The sPTT and Giesekus onsets also pass to another local minimum, at different places and in opposite directions. For sPTT this happens at $1-\beta\approx0.67$ for $b=10^4$ and at $0.64$ for $b=10^6$ and $10^8$, where $k_x$ increases and $1-c/U_0$ drops. For Giesekus it happens at $1-\beta\approx0.98$, where $k_x$ decreases and $1-c/U_0$ rises.
The solvent-free limit $\beta=0$ separates the models. The FENE-P fluid is stable there at $Re=0$, whereas the sPTT and Giesekus fluids remain unstable.

%
%
\section{Channel flow}
\label{sec:channel}

\begin{figure}
  \centering
  \includegraphics[width=0.9\textwidth]{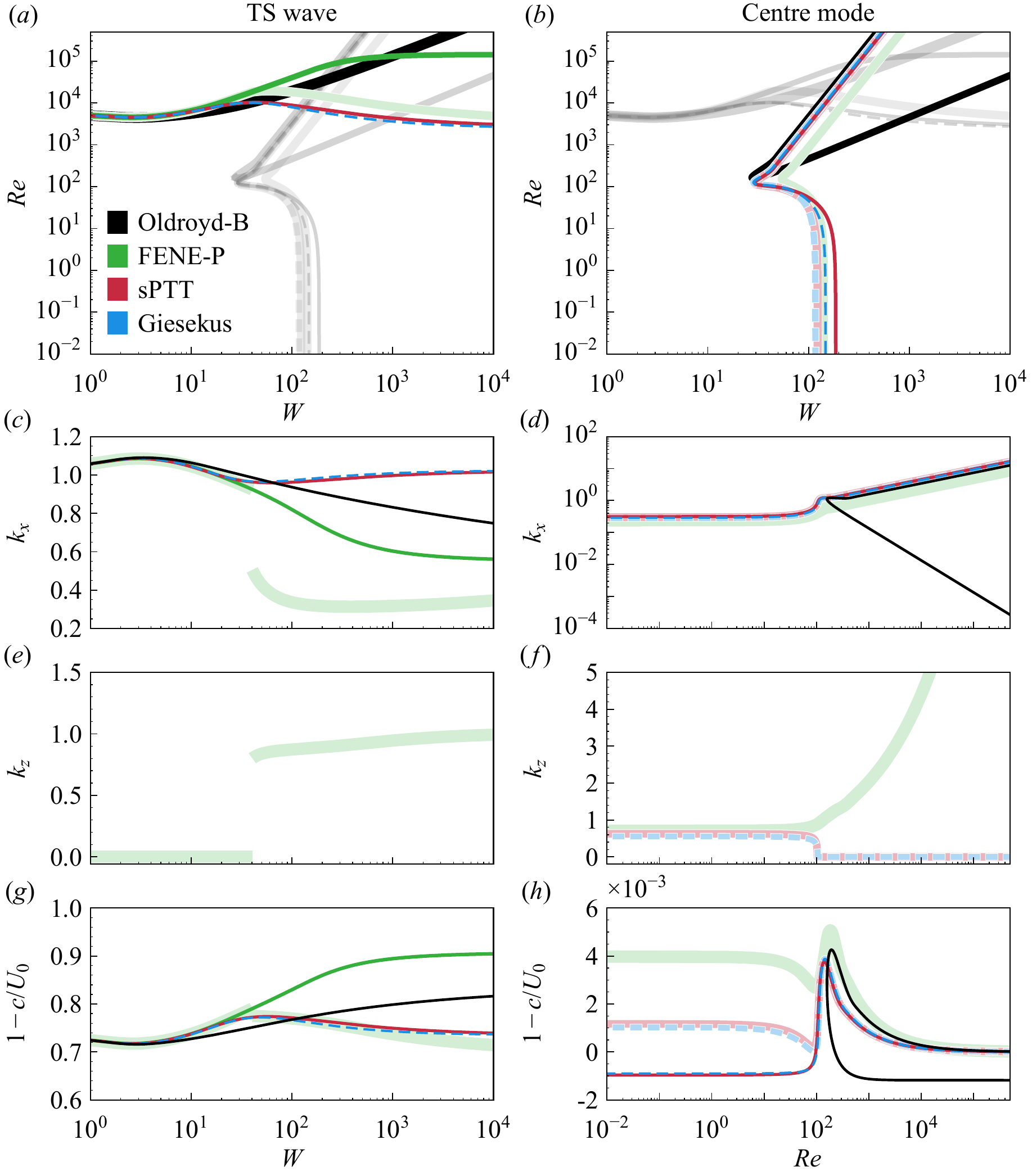}
  \caption{Channel flow, $\beta=0.65$, $b=10^4$. Neutral curves of (\textit{a}) the TS instability and (\textit{b}) the centre mode, with the other mode in grey, and along them (\textit{c},\,\textit{d}) $k_x$, (\textit{e},\,\textit{f}) $k_z$ of the 3D modes and (\textit{g},\,\textit{h}) $1-c/U_0$. For each colour, dark lines are 2D and light lines 3D. This figure shows that three-dimensionality is most important in the FENE-P fluid, where it lowers the critical $Re$ of the TS wave and is needed for the centre mode to be unstable.}
  \label{fig:channel_headline}
\end{figure}

Channel flow differs from pipe flow in two respects. It has a second instability, the Tollmien-Schlichting (TS) instability, in addition to the centre mode, and both instabilities may first appear as 3D instabilities in the nonlinear models as 2D disturbances are not necessarily preferred initially (\S\,\ref{sec:linear}). Figure~\ref{fig:channel_headline} gives an overview at $\beta=0.65$ and $b=10^4$, with the TS wave on the left and the centre mode on the right, before the two are considered in turn at other values of $b$.

The TS neutral curves of all four fluids agree at small $W$ and then separate (figure~\ref{fig:channel_headline}\textit{a}). The Oldroyd-B curve grows without bound \citep{guanhan2027}. The sPTT and Giesekus curves peak at $Re\approx10^4$ and fall towards the solvent value $5772.22\,\beta^2$ in \eqref{eq:ReN}, whereas the 2D FENE-P curve rises to a higher plateau. The 3D FENE-P curve leaves the 2D one at $W\approx40$ and soon decreases. There $k_z$ jumps up from $0$ to about $0.8$ and $k_x$ jumps down (figure~\ref{fig:channel_headline}\textit{c},\,\textit{e}), indicating that the 3D wave is a distinct oblique mode and not a modification of the 2D one. The phase speed stays well below $U_0$ throughout (figure~\ref{fig:channel_headline}\textit{g}) and tends to a constant as $W\to\infty$.

For the centre mode (figure~\ref{fig:channel_headline}\textit{b}), the sPTT and Giesekus upper branches stay close to that of Oldroyd-B and the lower branches bend down to $Re=0$, as in the pipe. The FENE-P mode is unstable in 3D but has no 2D neutral curve at this $b$. It is oblique along its whole neutral curve, whereas the sPTT and Giesekus modes are oblique only on the lower branch, including at $Re=0$, as \citet{skene2026} found for sPTT, and have $k_z=0$ on the upper branch (figure~\ref{fig:channel_headline}\textit{f}). In all cases $k_x$ grows along the upper branch and $c$ stays close to $U_0$. Neither of them jumps along the neutral curves (figure~\ref{fig:channel_headline}\textit{d},\,\textit{h}), indicating that there is no branch switching. The same holds at the other values of $b$ considered below.

\subsection{TS instability}
\label{sec:channel_ts}

\begin{figure}
  \centering
  \includegraphics[width=\textwidth]{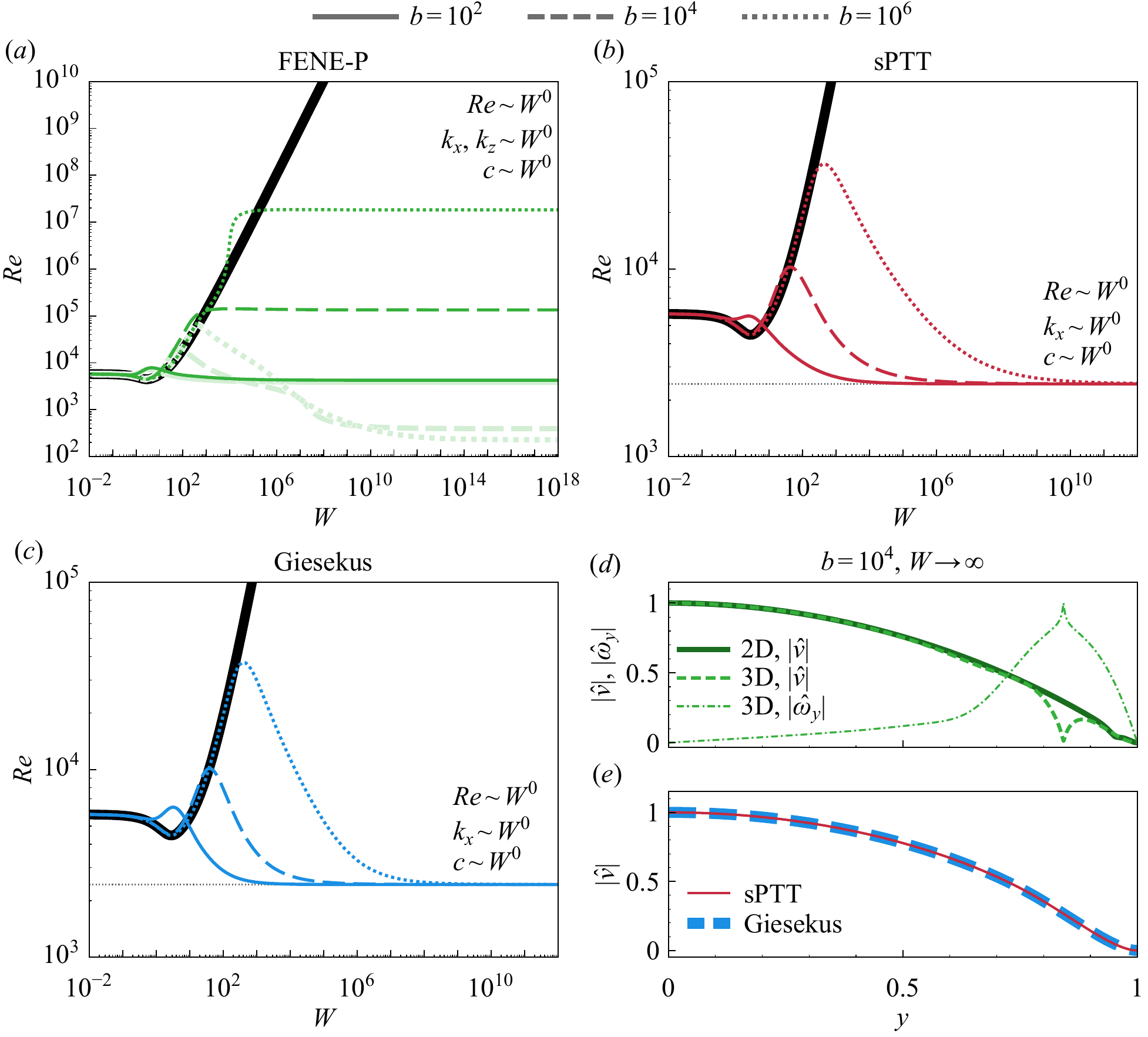}
  \caption{Channel flow, TS wave, $\beta=0.65$. (\textit{a}--\textit{c}) Neutral curves for $b=\{10^2,10^4,10^6\}$, with Oldroyd-B in black. Thin dark lines are 2D and thick light lines 3D (FENE-P only, since they coincide with the 2D ones for sPTT and Giesekus). The thin grey line in (\textit{b},\,\textit{c}) is $5772.22\,\beta^2$. (\textit{d},\,\textit{e}) Eigenfunctions as $W\to\infty$ at $b=10^4$, normalised by their maxima, for (\textit{d}) FENE-P in 2D ($Re=1.344\times10^5$, $k_x=0.5564$) and 3D ($Re=393.2$, $k_x=3.547$, $k_z=0.968$) and (\textit{e}) sPTT and Giesekus ($Re=2439$, $k_x=1.021$). This figure shows that at large $W$ the critical $Re$ levels off in all three nonlinear models, at the solvent value for sPTT and Giesekus but at values that depend on $b$ for FENE-P.}
  \label{fig:channel_ts}
\end{figure}

Figure~\ref{fig:channel_ts}(\textit{a}--\textit{c}) follows the TS wave at different $b$ to much larger $W$. In all three nonlinear models the critical $Re$, the wavenumbers and the phase speed tend to constants as $W\to\infty$, in contrast to the growth $Re\approx292(1-\beta)W$ in the Oldroyd-B fluid \citep{guanhan2027}. With $y=O(1)$ near the wall, where the elasto-inertial critical layers lie \citep{guanhan2027}, \eqref{eq:estimate:a} gives the departure from Oldroyd-B at $W=O(\sqrt b)$ as well.

In the FENE-P fluid the constant depends on $b$ and on whether the disturbance is 2D or 3D (figure~\ref{fig:channel_ts}\textit{a}). As $b$ increases from $10^2$ to $10^4$ and $10^6$, it rises from about $4.25\times10^3$ to $1.344\times10^5$ and $1.83\times10^7$ in 2D, but falls from $3.86\times10^3$ to $393$ and $228$ in 3D. For $b\geqslant10^4$ the 3D wave is therefore far more unstable than the 2D one, and even more unstable than the TS wave of the solvent. The $W$ needed to reach the constant grows with $b$. In the sPTT and Giesekus fluids (figure~\ref{fig:channel_ts}\textit{b},\,\textit{c}) the constant is the solvent value $5772.22\,\beta^2=2439$ for every $b$, in both 2D and 3D. The TS wave of these two fluids has no preference for three-dimensionality, and its lowest critical $Re$ is always that of 2D disturbances. The curves first follow Oldroyd-B to a peak that grows with $b$ and lies at $W\approx0.4\sqrt b$ for $b\geqslant10^4$, and then fall.

These limits follow from the OS equations, since $U\to(1-y^2)/\beta$ away from the centreline in all three models. In the sPTT and Giesekus fluids the polymer stress perturbation vanishes as $W\to\infty$, leaving the OS equation of the solvent flow,
\begin{align}
&\beta D^4\hat v-\left[2\beta k_x^2+\mathrm{i}k_xRe\,(U-c)\right]D^2\hat v\notag\\
&\quad+\left[\beta k_x^4+\mathrm{i}k_xRe\left(k_x^2(U-c)+D^2U\right)\right]\hat v=0.
\label{eq:TSsolv}
\end{align}

This is the Newtonian OS equation with Reynolds number $Re/\beta^2$ and phase speed $\beta c$, which gives \eqref{eq:ReN} for every $b$. The eigenfunctions in figure~\ref{fig:channel_ts}(\textit{e}) both coincide with the Newtonian one, and they are smooth at the critical point $U=c$.

In the FENE-P fluid the perturbation stress survives. The key term is the last one in \eqref{eq:Rhat:a}. Where the laminar flow is shear-thinned, $f\gg1$, and the streamwise component of this term is $f^2\,\mathrm{tr}\,\hat{\boldsymbol c}$, against only $f\,\mathrm{tr}\,\hat{\boldsymbol c}$ for sPTT in \eqref{eq:Rhat:b}. A disturbance that stretches the chains is therefore resisted a factor $f$ more strongly in FENE-P, whose fully stretched chains behave like inextensible fibres aligned with the flow. The perturbation $\hat{\boldsymbol\tau}$ of the polymer stress reduces to a tension along these fibres,
\begin{equation}
\hat\tau_{11}=2(1-\beta)\,b\left(\mathrm{i}k_x\hat u+\frac{DU}{U-c}\,\hat v\right),
\label{eq:tension}
\end{equation}
which stays finite as $W\to\infty$. The OS equations then become, for 3D disturbances,
\refstepcounter{equation}\label{eq:TSfe3}\sublabel{a}{eq:TSfe3:a}\sublabel{b}{eq:TSfe3:b}%
\begin{align}
&\beta D^4\hat v-\left[2\beta\tilde k^2+\mathrm{i}k_xRe\,(U-c)+2(1-\beta)\,b\,\frac{k_x^4}{\tilde k^2}\right]D^2\hat v\notag\\
&\quad+2(1-\beta)\,b\,k_x^2\,\frac{DU}{U-c}\,D\hat v
+\Bigl[\beta\tilde k^4+\mathrm{i}k_xRe\left(\tilde k^2(U-c)+D^2U\right)\notag\\
&\quad+2(1-\beta)\,b\,k_x^2\left(\frac{D^2U}{U-c}-\frac{(DU)^2}{(U-c)^2}\right)\Bigr]\hat v
+2(1-\beta)\,b\,\frac{k_x^3k_z}{\tilde k^2}\,D\hat\omega_y=0,\tag{\theequation\textit{a}}\\[6pt]
&\beta D^2\hat\omega_y-\left[\beta\tilde k^2+\mathrm{i}k_xRe\,(U-c)+2(1-\beta)\,b\,\frac{k_x^2k_z^2}{\tilde k^2}\right]\hat\omega_y\notag\\
&\quad+2(1-\beta)\,b\,\frac{k_x^3k_z}{\tilde k^2}\,D\hat v
-\left[\mathrm{i}k_zRe+2(1-\beta)\,b\,\frac{k_xk_z}{U-c}\right]DU\,\hat v=0,\tag{\theequation\textit{b}}
\end{align}
where $\tilde k^2=k_x^2+k_z^2$, and for 2D disturbances
\begin{align}
&\beta D^4\hat v-\left[2\beta k_x^2+\mathrm{i}k_xRe\,(U-c)+2(1-\beta)\,b\,k_x^2\right]D^2\hat v
+2(1-\beta)\,b\,k_x^2\,\frac{DU}{U-c}\,D\hat v\notag\\
&\quad+\Bigl[\beta k_x^4+\mathrm{i}k_xRe\left(k_x^2(U-c)+D^2U\right)\notag\\
&\qquad+2(1-\beta)\,b\,k_x^2\left(\frac{D^2U}{U-c}-\frac{(DU)^2}{(U-c)^2}\right)\Bigr]\hat v=0.
\label{eq:TSfe2}
\end{align}
The terms proportional to $(1-\beta)\,b$ are the tension of the polymers. To avoid stretching them, a 2D wave must become long, with $k_x=0.556$ at $b=10^4$ against $1.021$ in the solvent, at the cost of a high critical $Re$. A spanwise wavenumber relieves this constraint, so that the 3D wave is far more unstable.

The tension also makes \eqref{eq:TSfe3} and \eqref{eq:TSfe2} singular at the critical point $y_c$, where $U=c$. The velocity $\hat v$ in figure~\ref{fig:channel_ts}(\textit{d}) nevertheless passes smoothly through it, with a continuous slope, and $\hat\omega_y$ is continuous there. In 3D, $|\hat v|$ decreases from the centreline to a sharp minimum close to zero at $y_c=0.84$, rises to a small second peak and vanishes at the wall, while $|\hat\omega_y|$ grows from zero on the centreline to a sharp peak at $y_c$. In 2D, $|\hat v|$ falls steadily towards the wall and has only a slight bend at $y_c=0.95$, where it is already small.

\subsection{Centre mode instability}
\label{sec:channel_cm}

\begin{figure}
  \centering
  \includegraphics[width=\textwidth]{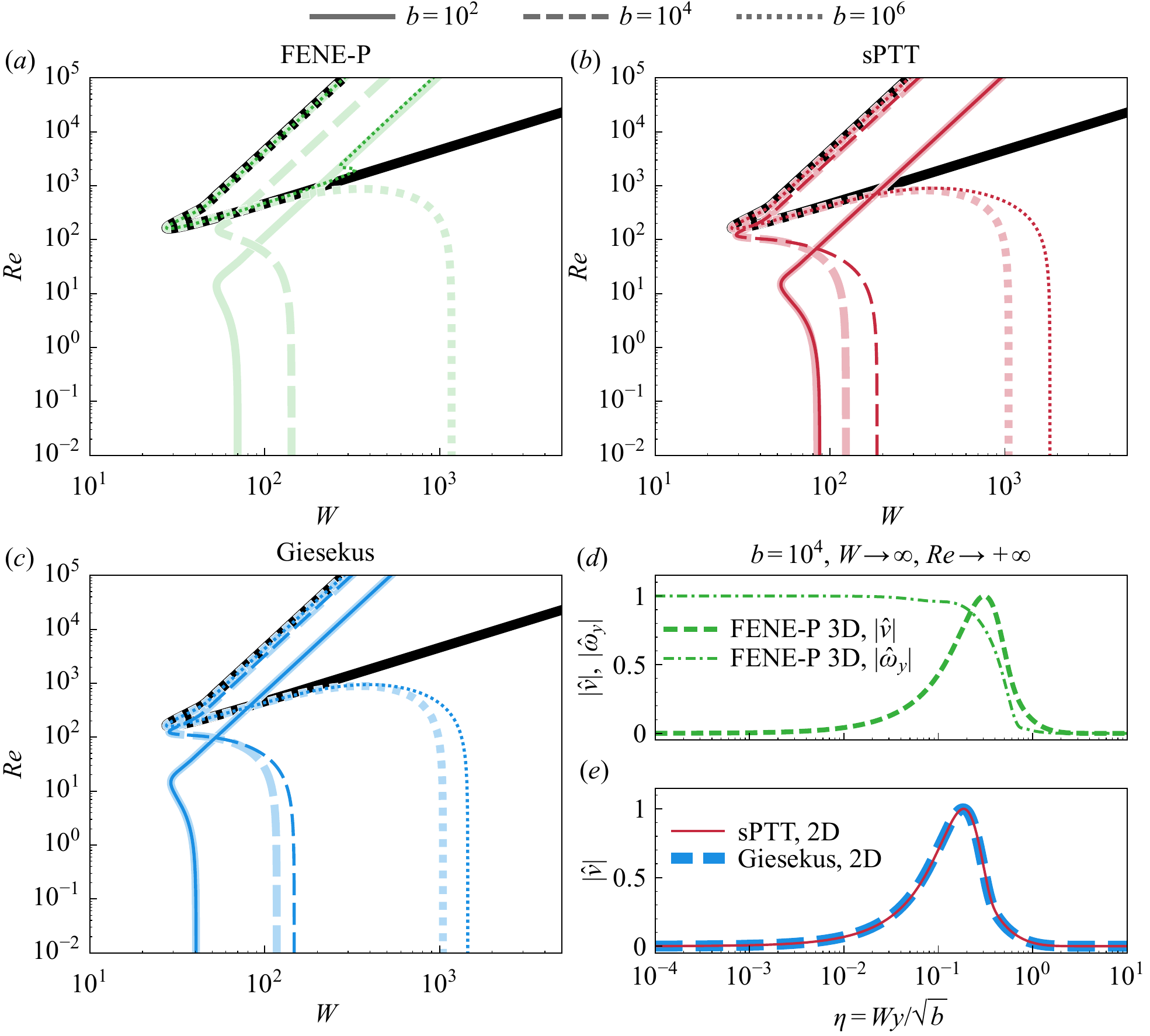}
  \caption{Channel flow, centre mode, $\beta=0.65$. (\textit{a}--\textit{c}) Neutral curves for $b=\{10^2,10^4,10^6\}$, with Oldroyd-B in black. Thin dark lines are 2D and thick light lines 3D. (\textit{d},\,\textit{e}) Eigenfunctions on the upper branch as $W\to\infty$ at $b=10^4$, each normalised by its maximum, against $\eta=Wy/\sqrt b$. This figure shows that the upper branch hardly depends on the model once $b$ is large, whereas the lower branch reaches $Re=0$, for FENE-P only in 3D.}
  \label{fig:channel_cm}
\end{figure}

The centre mode of channel flow responds to $b$ as it does in the pipe (figure~\ref{fig:channel_cm}\textit{a}--\textit{c}). As $b$ increases, the upper branch converges to that of Oldroyd-B, with $Re/W^3$ rising to the Oldroyd-B value, whereas the lower branch leaves it at $W\sim\sqrt b$, as \eqref{eq:estimate:a} implies.

What is new in the channel is three-dimensionality. \citet{skene2026} have found that 3D disturbances are the most unstable ones for sPTT, and we find the same near $Re=0$ for Giesekus and FENE-P. In the sPTT and Giesekus fluids the lower branch reaches $Re=0$ in both 2D and 3D, but at a smaller $W$ in 3D. The gap is negligible at $b=10^2$ and grows with $b$. At $b=10^6$, $W_0$ is $1.81\times10^3$ in 2D against $1.05\times10^3$ in 3D for sPTT, and $1.45\times10^3$ against $1.05\times10^3$ for Giesekus.

In the FENE-P fluid the three-dimensional effects are more profound. At $b=10^2$ and $10^4$ the 2D centre mode is stable, whereas a 3D centre mode instability reaches $Re=0$ at $W_0=70$ and $142$. At $b=10^6$ the 2D centre mode is unstable, but its lower branch turns upwards, as that of region A does in the pipe, and only the 3D one reaches $Re=0$, at $W_0=1.17\times10^3$. The direction in which the lower branch turns reflects two competing effects. Shear thinning reduces the streamwise normal stress of the laminar flow, which destabilises the lower branch in all three models, whereas the stiffening of the FENE-P polymer chains (\S\,\ref{sec:channel_ts}) stabilises it. The stiffening wins in 2D but not in 3D.

As $W\to\infty$ on the upper branch, the eigenfunctions again depend only on the rescaled coordinate, here $\eta=Wy/\sqrt b$, and collapse to $y=0$ (figure~\ref{fig:channel_cm}\textit{d},\,\textit{e}). The sPTT and Giesekus modes are 2D and almost identical, with $|\hat v|$ peaking at $\eta\approx0.18$. The FENE-P mode is oblique, with $k_z/k_x\approx1.86$, and extends further out, with $|\hat v|$ peaking at $\eta\approx0.31$ and $|\hat\omega_y|$ on the centreline.

\begin{figure}
  \centering
  \includegraphics[width=\textwidth]{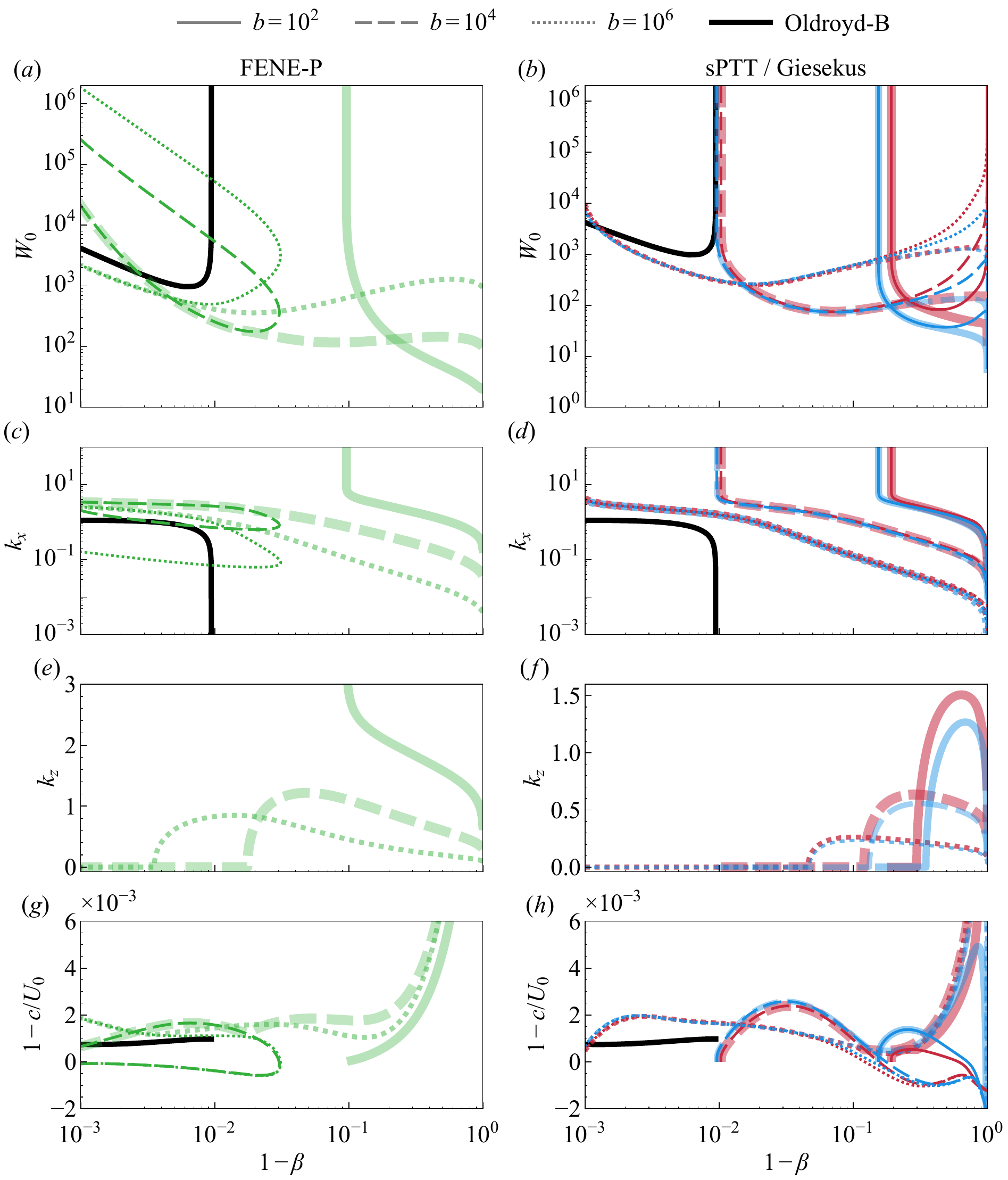}
  \caption{Channel flow, centre mode at $Re=0$ for $0<\beta\leqslant0.999$, with FENE-P (green) on the left, sPTT (red) and Giesekus (blue) on the right, and Oldroyd-B in black. Thin lines are 2D and thick translucent lines 3D, minimised over $k_z$ including $k_z=0$. (\textit{a},\,\textit{b}) $W_0$ against $1-\beta$ and, along the same curves, (\textit{c},\,\textit{d}) $k_x$, (\textit{e},\,\textit{f}) $k_z$ of the 3D onset and (\textit{g},\,\textit{h}) $1-c/U_0$, where the oblique curves continue beyond the range shown. Where $k_z=0$ the 3D onset is the 2D one. For $1-\beta\lesssim0.03$ the 2D neutral curve of FENE-P crosses $Re=0$ twice at $b=10^4$ and $10^6$, and both values of $W$ are shown. The key observation is that three-dimensionality lowers $W_0$ in all but dilute solutions, and it lets the FENE-P fluid be unstable far beyond its 2D range.}
  \label{fig:onset_channel}
\end{figure}

Figure~\ref{fig:onset_channel}(\textit{a},\,\textit{b}) follows $W_0$ over $\beta\in(0,0.999]$. The Oldroyd-B fluid is unstable at $Re=0$ only for $1-\beta\lesssim0.0095$ \citep{khalid2021prl,kerswellpage2024}. For FENE-P the 3D effect is decisive (figure~\ref{fig:onset_channel}\textit{a}). The 2D instability is confined to $1-\beta\lesssim0.03$, so that the centre mode at $1-\beta\gtrsim0.03$ is unstable at $Re=0$ only in 3D. In 3D, however, FENE-P has the widest range of all models. Every $\beta$ in $0<\beta\leqslant0.999$ is unstable at sufficiently high $b$, and at $b=10^4$ this already holds for FENE-P but not for the other two.

Figure~\ref{fig:onset_channel}(\textit{e},\,\textit{f}) shows where three-dimensionality enters. In the sPTT and Giesekus fluids the onset is 2D at small $1-\beta$, and $k_z$ grows continuously from zero once $1-\beta$ exceeds a threshold, which decreases as $b$ increases. For sPTT this threshold is $0.30$, $0.12$ and $0.046$ at $b=10^2$, $10^4$ and $10^6$, and for Giesekus it is $0.35$, $0.13$ and $0.047$. This explains why the gap between 2D and 3D in figure~\ref{fig:channel_cm}(\textit{b},\,\textit{c}) grows with $b$, since $\beta=0.65$ lies close to the threshold at $b=10^2$ but far beyond it at $b=10^6$. As $\beta$ tends to $0$ the 3D $W_0$ drops in both fluids, sharply for Giesekus at every $b$ and for sPTT at $b=10^2$.

In the sPTT and Giesekus fluids $k_x$ of the oblique mode stays close to that of the 2D one over most of the range, but the phase speed does not (figure~\ref{fig:onset_channel}\textit{d},\,\textit{h}). At low $\beta$ the 2D sPTT mode travels slightly faster than the fluid on the centreline, with $1-c/U_0\approx-1.2\times10^{-3}$.
At $\beta=0$ the centre mode of channel flow is unstable at $Re=0$ in all three nonlinear models once 3D disturbances are allowed. In 2D only the Giesekus fluid is unstable there.
At the same $b$, all three nonlinear models have a smaller lowest $W_0$ in the channel than in the pipe (table~\ref{tab:W0}), and they need a smaller $b$ to be unstable over $0<\beta\leqslant0.999$.

\section{Discussion}
\label{sec:conclusions}

We have examined how shear thinning changes the linear instabilities of viscoelastic pipe and channel flow, by comparing FENE-P, sPTT and Giesekus fluids with a benchmark Oldroyd-B fluid. The three models are compared at the same value of $b$, which is the squared maximum extensibility $L^2$ for FENE-P, the inverse extensibility parameter $1/\epsilon$ for sPTT and two thirds of the inverse mobility parameter, $2/(3\alpha)$, for Giesekus. Putting all their neutral curves together on the same plots has presented an opportunity to highlight their similarities and differences.

In pipe flow, there is no Tollmien-Schlichting instability but the centre mode exists and can reach $Re=0$ in all four fluids. In an Oldroyd-B fluid, this inertialess instability requires $\beta>0.910$ and $W\geqslant1.86\times10^4$, occurring for $k_x=O(1)$ in contrast with what was considered the lower branch at finite inertia with $k_x=O(1/W)$. In the FENE-P fluid, the inertialess centre mode originates from a second disconnected unstable region, separate from the usual centre-mode region at moderate $\beta$. At $\beta=0$ only the sPTT and Giesekus fluids remain unstable at $Re=0$.
There are also some peculiar non-axisymmetric modes in a Giesekus fluid only which become unstable at high $Re$ and are not centre modes.

In channel flow, the TS instability survives to arbitrarily large $W$, but at a constant critical $Re$ for finite $b$. This shows that the limits $b \rightarrow \infty$ and $W \rightarrow \infty$ are not interchangeable: $W \rightarrow \infty$ for an Oldroyd-B fluid has $Re \rightarrow \infty$ \citep{guanhan2027}. In sPTT and Giesekus fluids, $Re$ tends to the solvent value $5772.22\,\beta^2$. In FENE-P fluids with large $b$ the stretched polymer chains act to stabilise the 2D instability but not the 3D one. Three-dimensionality matters just as much for the FENE-P centre mode, which can be unstable in 3D when it is stable in 2D. At $Re=0$ it also makes the centre mode oblique in the other two models, except in dilute solutions. The important conclusion here is that two-dimensional calculations are not enough to discern the stability properties of shear-thinning fluids in a channel.

The estimate, $\mathrm{tr}\,\boldsymbol C/b\sim W^2y^2/b$, helps explain how both instabilities depart from the Oldroyd-B situation: the neutral curve for a shear-thinning model departs from the Oldroyd-B curve when this ratio becomes $O(1)$. The neutral TS and lower-branch centre mode eigenfunctions extend over $y=O(1)$ and therefore feel shear thinning when $W\sim\sqrt b$ which signals when the lower centre mode branches start to depart from the Oldroyd-B case. In contrast, the upper-branch centre mode neutral eigenfunction is concentrated  within $O(1/W)$ of the centreline, where this ratio is only $O(1/b)$ at every $W$. As a result all the models studied here have the same centre mode upper branch scalings as the Oldroyd-B fluid.

From a broader perspective, the linear stability results described here reveal a certain level of robustness across the four models and two geometries studied. Exact parameter thresholds vary but qualitatively mostly the same features exist. In particular, 
1. all give inertialess centre mode instabilities in a pipe and a channel - a new finding for Oldroyd-B, FENE-P and Giesekus in a pipe (see figures~\ref{fig:pipe_headline}\textit{a} and \ref{fig:channel_headline}\textit{b} together with \citealt{khalid2021prl}; \citealt{richardsonjones2025}),
2. all have the same centre mode upper branch behaviour where  the Reynolds number $Re \sim W^3$ with $W$ the Weissenberg number
(see figures~\ref{fig:pipe_headline}\textit{a} and \ref{fig:channel_headline}\textit{b}), and 
3. all have a TS neutral curve which survives to arbitrarily large $W$ in a channel, although the $Re$-asymptote is independent of $W$ for all but the Oldroyd-B model where $Re \sim W$ (see figures~\ref{fig:channel_headline}\textit{a} and \ref{fig:channel_ts}\textit{a}--\textit{c}). 
The centre mode lower branch in a channel is the most sensitive to shear-thinning and for commonly-used values of shear-thinning turns away at low $W$ from the $Re \sim W$ Oldroyd-B lower branch to steeply plunge  down to $Re=0$ with minimal change in $W$ (see figure~\ref{fig:channel_cm}\textit{a}--\textit{c} - this latter behaviour is seen for Oldroyd-B in the pipe, see figure~\ref{fig:pipe_headline}\textit{a}).
Also in pipe flow, there are non-axisymmetric modes just found in the Giesekus model but then only at large $Re$.

Looking ahead, a possible next step is to follow the finite-amplitude states that emerge from these neutral curves and to establish whether they lead to elastic or elasto-inertial turbulence. We hope to report on this in the near future.


\begin{bmhead}[Declaration of interests.]
The authors report no conflict of interest.
\end{bmhead}

\begin{bmhead}[Statement of AI use.]
Claude (Anthropic) was used to help write the numerical codes and run them on the computing clusters.
\end{bmhead}


\begin{appen}
\section{Non-axisymmetric modes in Giesekus pipe flow}\label{app:n1}

In pipe flow, the only unstable non-axisymmetric modes that we found belong to the Giesekus fluid. At their lowest critical $Re$ they are most unstable at $k_x=0$. As $k_x\to0$, the unstable mode has $c_i\to\infty$ such that its growth rate $k_xc_i$ remains positive, while its frequency $k_xc_r$ vanishes. They are therefore stationary, streamwise-independent disturbances and not centre modes. The most unstable one has $n=1$: at $b=10^4$ and $\beta=\{0.65,0.8,0.9\}$, the lowest critical $Re$ of the modes with $n=2$ and $3$ is about $7$--$8$ and $10$--$11$ times larger. The $n=1$ mode is unstable above the thin lines in figure~\ref{fig:pipe_n1}(\textit{a}), which are drawn for $b=10^4$ together with the Giesekus centre-mode neutral curves of figure~\ref{fig:pipe_beta}(\textit{b}), continued here to larger $W$ and $Re$. Around the minimum and along the right branch of these lines the most unstable wavenumber is $k_x=0$. Along the left branch, at $W<68$, $76$ and $80$ for $\beta=0.65$, $0.8$ and $0.9$, it is instead small but non-zero, $0<k_x<4\times10^{-5}$, and the mode is no longer stationary.

The minimum of the $n=1$ neutral curve is at $Re=2.48\times10^5$, $6.61\times10^5$ and $1.69\times10^6$ for $\beta=0.65$, $0.8$ and $0.9$, with $W=242$, $246$ and $250$ respectively. This curve crosses the upper branch of the centre mode at $(W,Re)=(296,\,2.52\times10^5)$, $(711,\,9.04\times10^5)$ and $(2767,\,5.58\times10^6)$ respectively. At smaller $W$ a stable range of $Re$ remains between the two curves, whereas at larger $W$ the two unstable regions overlap, so that the flow no longer restabilises above the upper branch. The $n=1$ mode is also unstable at $W$ below the lowest onset of the centre mode ($W=24.3$, $34.0$ and $62.8$), but only for $Re>4.4\times10^9$, $9.3\times10^7$ and $9.0\times10^6$ respectively.

Figure~\ref{fig:pipe_n1}(\textit{b}) shows the $n=1$ mode at the minimum of its neutral curve for $\beta=0.65$. It consists of a pair of streamwise rolls and of one fast and one slow streak, which are strongest at $r=0.46$. The rolls are weak: their radial and azimuthal velocities are at most $7.4\times10^{-5}$ of the largest streamwise velocity of the streaks. The rolls create the streaks by lift-up, as in a Newtonian fluid. The streaks in turn perturb the conformation tensor, and the quadratic term of the Giesekus model \eqref{eq:Giesekus} couples the resulting $\hat c_{13}$, through the laminar shear component $C_{12}$, to $\hat c_{23}$, whose stress drives the rolls. The mode disappears if either the lift-up term $Re\,\hat u_r\,\mathrm{d}U/\mathrm{d}r$ is removed from the streamwise momentum equation, or the coupling term $(2/3b)\,C_{12}\hat c_{13}$ is removed from the equation for $\hat c_{23}$. The other three models have no such coupling, which is likely why we did not find this mode in them.

%
%
\begin{figure}
  \centering
  \includegraphics[width=\textwidth]{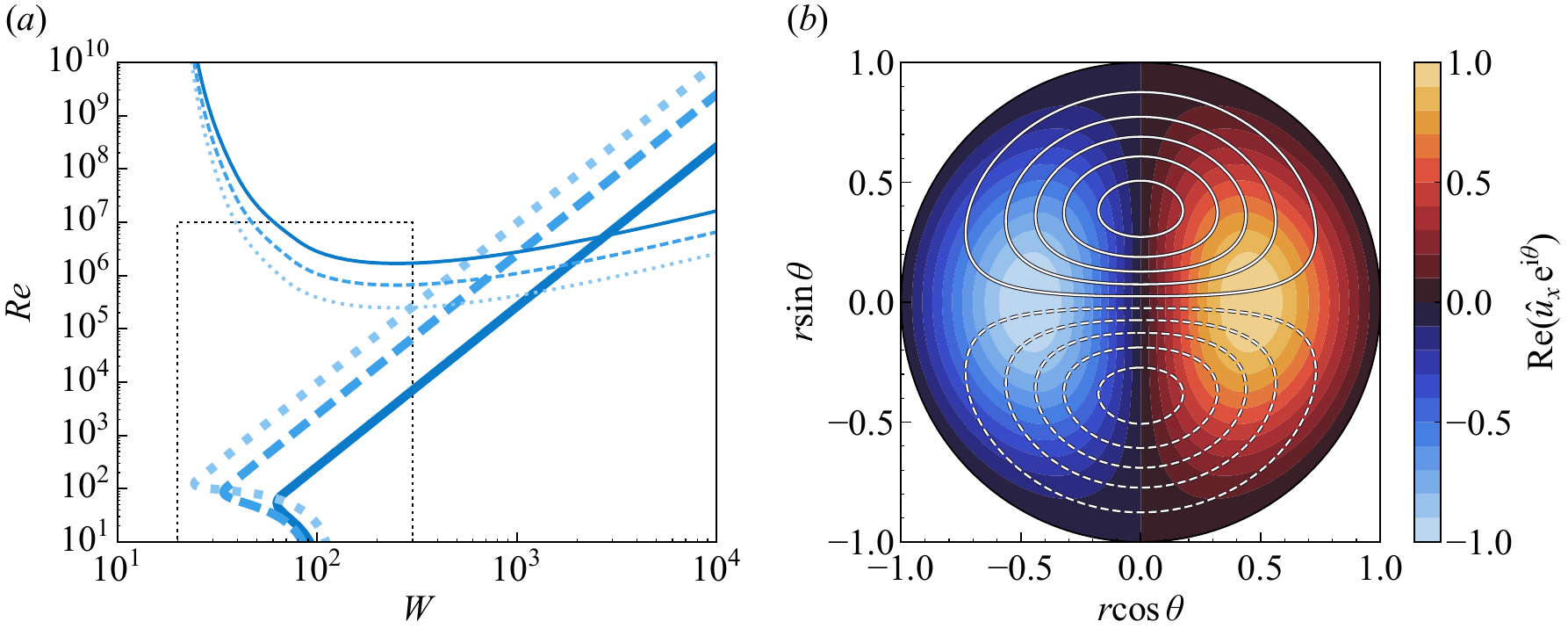}
  \caption{Giesekus pipe flow, $b=10^4$. (\textit{a}) Neutral curves at $\beta=0.9$ (solid), $0.8$ (dashed) and $0.65$ (dotted) of the $n=1$ mode at its most unstable $k_x$ (thin lines), which is unstable above them, and of the centre mode (thick lines), continued from figure~\ref{fig:pipe_beta}(\textit{b}) to larger $W$ and $Re$. The black dotted box shows the range of figure~\ref{fig:pipe_beta}(\textit{b}). (\textit{b}) The $n=1$ mode at the minimum of its neutral curve for $\beta=0.65$, $(W,Re)=(242,\,2.48\times10^5)$, where $k_x=0$: streamwise velocity $\mathrm{Re}(\hat u_x\,\mathrm{e}^{\mathrm{i}\theta})$ normalised by its maximum (colours), and streamlines of the flow $(\hat u_r,\hat u_\theta)$ in the cross-section, anticlockwise where solid and clockwise where dashed. This figure shows that the $n=1$ mode needs a much larger $Re$ than the centre mode and crosses its upper branch, and at the largest $Re$ it is unstable at smaller $W$ than the centre mode.}
  \label{fig:pipe_n1}
\end{figure}
\end{appen}

\phantomsection
\addcontentsline{toc}{section}{References}
\bibliographystyle{jfm}
\bibliography{references}

@article{oldroyd1950,
  author  = {Oldroyd, J. G.},
  title   = {On the formulation of rheological equations of state},
  journal = {Proc. R. Soc. Lond. A},
  volume  = {200},
  pages   = {523--541},
  year    = {1950}
}

@article{bird1980,
  author  = {Bird, R. B. and Dotson, P. J. and Johnson, N. L.},
  title   = {Polymer solution rheology based on a finitely extensible bead--spring chain model},
  journal = {J. Non-Newtonian Fluid Mech.},
  volume  = {7},
  pages   = {213--235},
  year    = {1980}
}

@article{phanthien1977,
  author  = {Phan-Thien, N. and Tanner, R. I.},
  title   = {A new constitutive equation derived from network theory},
  journal = {J. Non-Newtonian Fluid Mech.},
  volume  = {2},
  pages   = {353--365},
  year    = {1977}
}

@article{giesekus1982,
  author  = {Giesekus, H.},
  title   = {A simple constitutive equation for polymer fluids based on the concept of deformation-dependent tensorial mobility},
  journal = {J. Non-Newtonian Fluid Mech.},
  volume  = {11},
  pages   = {69--109},
  year    = {1982}
}

@article{orszag1971,
  author  = {Orszag, S. A.},
  title   = {Accurate solution of the {O}rr--{S}ommerfeld stability equation},
  journal = {J. Fluid Mech.},
  volume  = {50},
  pages   = {689--703},
  year    = {1971}
}

@article{bistagnino2007,
  author  = {Bistagnino, A. and Boffetta, G. and Celani, A. and Mazzino, A. and Puliafito, A. and Vergassola, M.},
  title   = {Nonlinear dynamics of the viscoelastic {K}olmogorov flow},
  journal = {J. Fluid Mech.},
  volume  = {590},
  pages   = {61--80},
  year    = {2007}
}

@article{garg2018,
  author  = {Garg, P. and Chaudhary, I. and Khalid, M. and Shankar, V. and Subramanian, G.},
  title   = {Viscoelastic pipe flow is linearly unstable},
  journal = {Phys. Rev. Lett.},
  volume  = {121},
  pages   = {024502},
  year    = {2018}
}

@article{khalid2021,
  author  = {Khalid, M. and Chaudhary, I. and Garg, P. and Shankar, V. and Subramanian, G.},
  title   = {The centre-mode instability of viscoelastic plane {P}oiseuille flow},
  journal = {J. Fluid Mech.},
  volume  = {915},
  pages   = {A43},
  year    = {2021}
}

@article{groisman2000,
  author  = {Groisman, A. and Steinberg, V.},
  title   = {Elastic turbulence in a polymer solution flow},
  journal = {Nature},
  volume  = {405},
  pages   = {53--55},
  year    = {2000}
}

@article{samanta2013,
  author  = {Samanta, D. and Dubief, Y. and Holzner, M. and Sch{\"a}fer, C. and Morozov, A. N. and Wagner, C. and Hof, B.},
  title   = {Elasto-inertial turbulence},
  journal = {Proc. Natl Acad. Sci. USA},
  volume  = {110},
  pages   = {10557--10562},
  year    = {2013}
}

@article{datta2022,
  author  = {Datta, S. S. and Ardekani, A. M. and Arratia, P. E. and Beris, A. N. and Bischofberger, I. and McKinley, G. H. and Eggers, J. G. and L{\'o}pez-Aguilar, J. E. and Fielding, S. M. and Frishman, A. and others},
  title   = {Perspectives on viscoelastic flow instabilities and elastic turbulence},
  journal = {Phys. Rev. Fluids},
  volume  = {7},
  pages   = {080701},
  year    = {2022}
}

@article{dubief2023,
  author  = {Dubief, Y. and Terrapon, V. E. and Hof, B.},
  title   = {Elasto-inertial turbulence},
  journal = {Annu. Rev. Fluid Mech.},
  volume  = {55},
  pages   = {675--705},
  year    = {2023}
}

@article{chaudhary2021,
  author  = {Chaudhary, I. and Garg, P. and Subramanian, G. and Shankar, V.},
  title   = {Linear instability of viscoelastic pipe flow},
  journal = {J. Fluid Mech.},
  volume  = {908},
  pages   = {A11},
  year    = {2021}
}

@article{khalid2021prl,
  author  = {Khalid, M. and Shankar, V. and Subramanian, G.},
  title   = {Continuous pathway between the elasto-inertial and elastic turbulent states in viscoelastic channel flow},
  journal = {Phys. Rev. Lett.},
  volume  = {127},
  pages   = {134502},
  year    = {2021}
}

@article{shekar2019,
  author  = {Shekar, A. and McMullen, R. M. and Wang, S.-N. and McKeon, B. J. and Graham, M. D.},
  title   = {Critical-layer structures and mechanisms in elastoinertial turbulence},
  journal = {Phys. Rev. Lett.},
  volume  = {122},
  pages   = {124503},
  year    = {2019}
}

@article{shekar2021,
  author  = {Shekar, A. and McMullen, R. M. and McKeon, B. J. and Graham, M. D.},
  title   = {{T}ollmien--{S}chlichting route to elastoinertial turbulence in channel flow},
  journal = {Phys. Rev. Fluids},
  volume  = {6},
  pages   = {093301},
  year    = {2021}
}

@article{beneitez2023,
  author  = {Beneitez, M. and Page, J. and Kerswell, R. R.},
  title   = {Polymer diffusive instability leading to elastic turbulence in plane {C}ouette flow},
  journal = {Phys. Rev. Fluids},
  volume  = {8},
  pages   = {L101901},
  year    = {2023}
}

@article{dongzhang2022,
  author  = {Dong, M. and Zhang, M.},
  title   = {Asymptotic study of linear instability in a viscoelastic pipe flow},
  journal = {J. Fluid Mech.},
  volume  = {935},
  pages   = {A28},
  year    = {2022}
}

@article{kerswellpage2024,
  author  = {Kerswell, R. R. and Page, J.},
  title   = {Asymptotics of the centre-mode instability in viscoelastic channel flow: with and without inertia},
  journal = {J. Fluid Mech.},
  volume  = {991},
  pages   = {A13},
  year    = {2024}
}

@misc{guanhan2027,
  author       = {Guanhan, L. and Kerswell, R. R.},
  title        = {Asymptotics of the {T}ollmien--{S}chlichting instability in viscoelastic channel flow},
  howpublished = {arXiv:2612.33379},
  year         = {2026}
}

@article{castillo2022,
  author  = {{Castillo S{\'a}nchez}, H. A. and Jovanovi{\'c}, M. R. and Kumar, S. and Morozov, A. and Shankar, V. and Subramanian, G. and Wilson, H. J.},
  title   = {Understanding viscoelastic flow instabilities: {O}ldroyd-{B} and beyond},
  journal = {J. Non-Newtonian Fluid Mech.},
  volume  = {302},
  pages   = {104742},
  year    = {2022}
}

@article{zhang2013,
  author  = {Zhang, M. and Lashgari, I. and Zaki, T. A. and Brandt, L.},
  title   = {Linear stability analysis of channel flow of viscoelastic {O}ldroyd-{B} and {FENE-P} fluids},
  journal = {J. Fluid Mech.},
  volume  = {737},
  pages   = {249--279},
  year    = {2013}
}

@article{buza2022,
  author  = {Buza, G. and Page, J. and Kerswell, R. R.},
  title   = {Weakly nonlinear analysis of the viscoelastic instability in channel flow for finite and vanishing {R}eynolds numbers},
  journal = {J. Fluid Mech.},
  volume  = {940},
  pages   = {A11},
  year    = {2022}
}

@article{khalid2025,
  author  = {Khalid, M. and Badoni, A. and Dutta, D. and Naidu, P. and Subramanian, G. and Shankar, V.},
  title   = {Role of finite extensibility on the centre-mode instability in viscoelastic channel flow},
  journal = {J. Fluid Mech.},
  volume  = {1009},
  pages   = {A28},
  year    = {2025}
}

@misc{skene2026,
  author       = {Skene, C. S. and Oishi, J. S. and Burns, K. J. and Linkmann, M. and Vasil, G. M. and Morozov, A.},
  title        = {Purely elastic centre-mode instability in channel and pipe flows of a simplified {P}han-{T}hien--{T}anner fluid},
  howpublished = {arXiv:2611.14104},
  year         = {2026}
}

@article{wan2022,
  author  = {Wan, D. and Dong, M. and Zhang, M.},
  title   = {On the large-{W}eissenberg-number scaling laws in viscoelastic pipe flows},
  journal = {J. Fluid Mech.},
  volume  = {944},
  pages   = {A21},
  year    = {2022}
}

@article{furlan2022,
  author  = {Furlan, L. J. S. and Araujo, M. T. and Mendonca, M. T. and Brandi, A. C. and Souza, L. F.},
  title   = {Effects of anisotropy on the stability of {G}iesekus fluid flow},
  journal = {Phys. Fluids},
  volume  = {34},
  number  = {12},
  pages   = {124109},
  year    = {2022}
}

@article{grillet2002,
  author  = {Grillet, A. M. and Bogaerds, A. C. B. and Peters, G. W. M. and Baaijens, F. P. T.},
  title   = {Stability analysis of constitutive equations for polymer melts in viscometric flows},
  journal = {J. Non-Newtonian Fluid Mech.},
  volume  = {103},
  pages   = {221--250},
  year    = {2002}
}

@misc{richardsonjones2025,
  author       = {Richardson-Jones, A. and Page, J.},
  title        = {The centre-mode instability and arrowheads in channel flow of a {G}iesekus fluid},
  howpublished = {78th Annual Meeting of the APS Division of Fluid Dynamics, session J20},
  year         = {2025}
}

\end{document}